\documentclass{article}

\PassOptionsToPackage{numbers, compress}{natbib}
\usepackage[preprint]{neurips_2026}

\usepackage[utf8]{inputenc}
\usepackage[T1]{fontenc}
\usepackage{xcolor}
\definecolor{linkcolor}{rgb}{0.0,0.3,0.5}
\usepackage[hypertexnames=false,unicode,colorlinks=true,linkcolor=linkcolor,citecolor=linkcolor,filecolor=linkcolor,urlcolor=linkcolor,pdfusetitle]{hyperref}
\usepackage{url}
\usepackage{booktabs}
\usepackage{amsmath}
\usepackage{amsfonts}
\usepackage{amssymb}
\usepackage{nicefrac}
\usepackage{microtype}
\usepackage{graphicx}
\usepackage{xspace}
\usepackage{cleveref}

\newcommand{\gwskills}{\textcolor{linkcolor}{\texttt{gwSkills}}\xspace}
\newcommand{\gwbenchmarks}{\textcolor{linkcolor}{\texttt{gwBenchmarks}}\xspace}
\newcommand{\gwagent}{\textcolor{linkcolor}{\texttt{GWAgent}}\xspace}

\newcommand{\code}[1]{\textcolor{linkcolor}{\texttt{\detokenize{#1}}}}

\newcommand{\anakick}{\textcolor{linkcolor}{\texttt{AnaKickBench}}\xspace}
\newcommand{\mfsur}{\textcolor{linkcolor}{\texttt{MFSurBench}}\xspace}
\newcommand{\beyondgr}{\textcolor{linkcolor}{\texttt{BeyondGRBench}}\xspace}
\newcommand{\tbank}{\textcolor{linkcolor}{\texttt{TemplateBankBench}}\xspace}
\newcommand{\jev}{\textcolor{linkcolor}{Jev}\xspace}

\title{\gwskills: Curated skills and low-cost Jev routing close the weak-to-frontier agent gap in gravitational-wave research}

\author{%
  Tousif Islam \\
  Center for Gravitational Physics, University of Texas at Austin, Austin, TX 78712, USA\\
  \texttt{tousif.islam@austin.utexas.edu} \\
  \And
  Zihan Zhou \\
  Department of Physics, Princeton University, Princeton, NJ 08540, USA \\
  \And
  Digvijay Wadekar \\
  Center for Gravitational Physics, University of Texas at Austin, Austin, TX 78712, USA
}

\begin{document}

\maketitle

\begin{abstract}
Skills, packaged expert workflows that a large language model (LLM) agent can load on demand, are becoming a common way to inject domain knowledge into agents.
Whether they help on open-ended research problems, and whether agents pick the right skills from a library, remain unclear.
We study these questions on four diverse, research-grade gravitational-wave tasks, scored on held-out data by expert-written tests.
Across nine closed- and open-weight LLMs, curated skills and a tool loop that lets agents test and revise their work bring several smaller and earlier-generation models close to frontier performance, while the latest frontier models gain little.
For Claude Haiku 4.5, a small, earlier-generation model, two curated skills reduce the median error on one task by about 2.5 orders of magnitude, matching an expert baseline.
These gains can vanish as the library grows.
When the curated skills are installed alongside the full 112-skill \gwskills library\footnote{\url{https://github.com/tousifislam/gwSkills/}}, the agent rarely loads them, and generic prompt nudges do little to help; on one task, adding just eight library skills drops the fraction of sessions loading the curated skills from 100\% to zero.
However, a lightweight \jev router, which asks one yes/no question per skill before the session, substantially restores skill loading on all four tasks and recovers most of the accuracy gains of hand-assigned skills at negligible cost.
The same failure and recovery appear beyond gravitational-wave astronomy: with the full \textbf{SkillsBench} library installed, \jev raises the fraction of sessions that load a relevant skill from 8\% to 96\%.
Our results identify skill selection as a bottleneck for scientific LLM agents and show how automated routing lets smaller models benefit from expert guidance.
\end{abstract}

\section{Introduction}
\label{sec:intro}

\textbf{\textit{Large language model}} (LLM) agents increasingly assist with or automate parts of scientific workflows~\citep{2024arXiv240806292L,Gottweis2025CoScientist,Boiko2023Emergent,Novikov2025AlphaEvolve,VillaescusaNavarro2025TheDP,Xu2025OpenSP,Gandhi2025EnhancingAA,Ting2025EgentAA,Ple26_Madagents,Muk26_MARVEL,Wang2025AutomatedAD}.
Existing benchmarks test these agents on tasks ranging from fixing software bugs and training machine-learning models to reproducing published results~\citep{2023arXiv231006770J,chan2024mlebench,Wijk2024REBench,chen2024scienceagentbench,starace2025paperbench}.
Many of these evaluations focus on individual steps in a workflow, leaving open how reliably agents can carry out longer research tasks that require them to choose a method, test it, and revise their approach~\citep{Huang2023MLAgentBench,Siegel2024COREBench,Majumder2024DiscoveryBench,Laurent2024LABBench,Tian2024SciCode,Chung2025TPBench,Zhu2025CritPt,Kob25_Gravity_Bench}.
We study this question in gravitational-wave astronomy, where a single task can draw on gravitational physics, signal processing, machine learning, and high-performance computing~\citep{Cuoco:2020ogp}.
Previous work introduced \gwbenchmarks to test agents on research tasks in this field and found that most models struggled to complete them reliably~\citep{Islam:2026ona}.

Most research tasks draw on practical expertise, such as choosing an approximation, checking its assumptions, and diagnosing an unexpected result.
We give LLM agents access to this expertise by packaging expert workflows as reusable instructions, which we call \textbf{\textit{skills}}~\citep{Anthropic2025AgentSkills}.
Prior work has reported gains on more structured tasks~\citep{Li2026SkillsBench,Cheng2026SkillUtility,2023arXiv230516291W,Wang2024AWM,Zhao2023ExpeL}, but it remains unclear how much skills help on open-ended research problems.
As the skill library grows, agents also have to decide which skills to load~\citep{Qin2023ToolLLM,Patil2023Gorilla,Shi2025ToolRet,Gan2025RAGMCP}.
Recent studies find that agents load fewer relevant skills as the library grows, and that preselecting skills outside the agent restores much of the loss~\citep{Liu2026LostImplicitRouting,Song2026SkillShadowing}.
These studies use tasks with pass/fail verifiers, leaving open whether the same holds for open-ended research tasks scored on held-out data and whether a classification model can preselect relevant skills.
Because a single task can benefit from several skills, we can frame skill selection as a multilabel classification problem~\citep{Tsoumakas2007Multilabel}, with each skill judged relevant or irrelevant to the task.
This framing suggests that a \textbf{\textit{decision model}} designed for classification may be better suited to skill selection~\citep{Zhu2026JevAgentHarness}.

\begin{figure*}
  \centering
  \includegraphics[width=\textwidth]{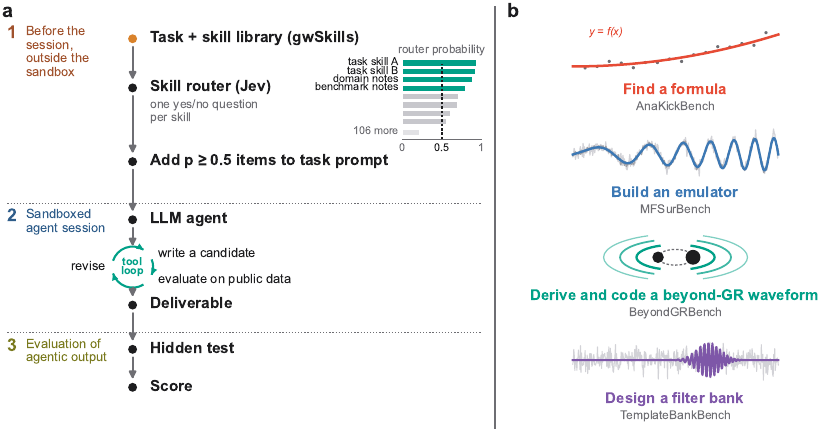}
  \caption{%
    \textbf{Overview of our framework.} \textbf{(a)} We show how skill routing works before an agent session.
    The router (\jev) answers one yes/no question per skill and selects up to four skills with a predicted relevance probability $p \geq 0.5$, in descending order of relevance probability.
    We add one line to the agent's instructions naming the selected skills.
    During the time-limited sandboxed session, the agent can load the selected skills as it tests and revises candidates using public data before exporting its best candidate.
    We then evaluate it on held-out data using expert-written scoring code.
    \textbf{(b)} We show the four research-grade GW tasks, which ask the agent to find a closed-form formula (\anakick), build a surrogate model (\mfsur), derive and code a published method from first principles (\beyondgr), or design a detection statistic for a gravitational wave search (\tbank).
    More details are in Sections~\ref{sec:intro} and~\ref{sec:framework}.%
  }
  \label{fig:framework}
\end{figure*}

\begin{figure*}
  \centering
  \includegraphics[width=\textwidth]{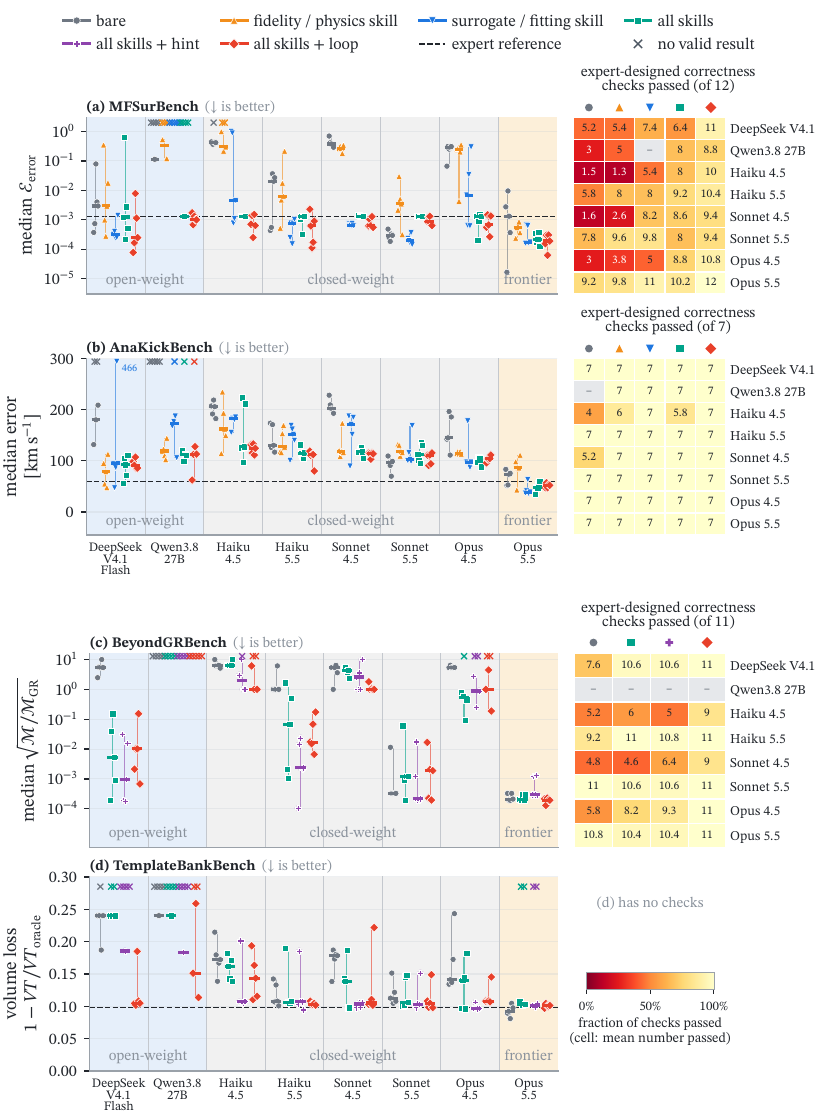}
  \caption{%
    \textbf{Agent performance on the four tasks in Fig.~\ref{fig:framework}.}
    We show five runs for each model and condition tested.
    Markers show individual scores, horizontal bars show medians over valid runs, and crosses mark runs without a valid result.
    Lower scores are better in all four panels.
    Dashed lines mark the expert references in (a), (b), and (d).
    In the tables, we report the mean number of correctness checks passed over valid runs, out of 12 in (a), 7 in (b), and 11 in (c).
    Cell shading shows the mean fraction of checks passed.
    On \mfsur, we find that Haiku 4.5, Sonnet 4.5, and Opus 4.5 match or improve on the expert reference in median error when given both curated skills and the tool loop.
    More details are in Section~\ref{sec:results}.%
  }
  \label{fig:arms_scores_checks_four_benches}
\end{figure*}

Building on \gwbenchmarks~\citep{Islam:2026ona}, we study four research-grade tasks that span different areas of gravitational-wave astronomy.
We ask agents to build multifidelity waveform surrogates~\citep{Field:2013cfa,Blackman:2017dfb,Islam:2022laz}, discover closed-form models of black-hole recoil~\citep{Campanelli:2007cga,Gonzalez:2007hi,Lousto:2011kp,Varma:2018aht}, implement waveform phase deformations beyond general relativity from a published paper~\citep{Mehta:2022pcn,Cipriani:2026xmx,Damour:2008gu,Pratten:2020ceb}, and design detection statistics for template-bank searches~\citep{Wadekar:2024zdq,Roulet:2024hwz}.
Across nine closed- and open-weight LLMs, we compare runs without skills, runs with directly assigned expert-curated skills, and runs in which the relevant skills must be selected from a larger library.
We also test an iterative tool loop that allows agents to evaluate and revise their candidates, drawing on prior work on tool use in LLM agents~\citep{2022arXiv221003629Y,2023arXiv230204761S,Shinn2023Reflexion,Madaan2023SelfRefine}, including \gwagent~\citep{Islam:2026zob} in gravitational-wave astronomy.
We then test whether a separate decision model can help the agent find the right skills before it starts working~\citep{Liu2026LostImplicitRouting,Zhu2026JevAgentHarness}.
In all our experiments, we track which skills the agents load and score their scientific outputs on held-out data using expert-written code~\citep{Kapoor2024AgentsThatMatter}.
Finally, we release \gwskills, a public library of 112 curated skills for gravitational-wave astronomy.

\paragraph{Main findings.}
\begin{itemize}
    \item We find that curated skills and a tool loop for testing and revising work bring smaller and earlier-generation models closer to frontier performance on several gravitational-wave tasks, while the newest models generally gain less.

    \item When we give Claude Haiku 4.5 a larger library to choose from, it loads relevant skills less often, and the gains from making those skills available can disappear.
    On one gravitational-wave task, adding eight unrelated skills alongside the two curated skills reduces observed loading to zero.
    We see a similar decline on SkillsBench, where loading falls from 13 of 24 sessions with only the needed skills installed to 2 of 24 with the full library.

    \item Pairing Haiku with \jev, a lightweight decision model~\citep{Zhu2026JevAgentHarness}, increases skill loading across all four gravitational-wave tasks and recovers much of the improvement in held-out scores.
    On SkillsBench, \jev restores loading to 23 of 24 sessions with the full library.

    \item Under the same routing setup, the open-weight contrastive model CLM-v0.1-8B restores loading on one of four gravitational-wave tasks and in 14 of 24 SkillsBench sessions.
    The benefit of preselecting skills depends on which decision model makes the selection.
\end{itemize}

\subsection{Models, harnesses, and computing resources}
\label{sec:models-harnesses}

We run six Anthropic models in Claude Code version 2.1.317\footnote{\url{https://github.com/anthropics/claude-code}}: Haiku 4.5 and 5.5, Sonnet 4.5 and 5.5, and Opus 4.5 and 5.5.
We run two open-weight models, DeepSeek V4.1 Flash and Qwen3.8 27B, through OpenRouter with provider fallbacks disabled\footnote{\url{https://openrouter.ai}.
The model identifiers are \texttt{deepseek/deepseek-v4.1-flash} (DeepInfra, FP8) and \texttt{qwen/qwen3.8-27b} (Chutes, FP8).}.
For these two models, we use a minimal harness that provides the same five tools as Claude Code (\texttt{Read}, \texttt{Write}, \texttt{Edit}, \texttt{Bash}, and \texttt{Skill}).
Both harnesses use the same sandbox and command permissions.
We compare two decision models for skill selection.
The first is \jev, a closed System One model from TypeSafe AI that returns a probability in response to a typed yes/no question about each skill\footnote{\url{https://typesafe.ai/blog/introducing-system-one-models-and-jev}.
We use the \texttt{jev-latest} model alias.}.
The second is CLM-v0.1-8B, an open-weight Contrastive Language Model from Stanford and NVIDIA built on a frozen Qwen3-8B encoder\footnote{The weights are available under the Apache 2.0 license at \url{https://huggingface.co/Contrastive-LM/CLM-v0.1-8B}.
The code is available at \url{https://github.com/Contrastive-LM/CLM}.}.
We give both models the same yes/no question for each skill.

\section{Benchmarks and framework}
\label{sec:framework}

\subsection{Tasks}
\label{sec:tasks}

We study four kinds of scientific work in gravitational-wave astronomy: deriving a closed-form fit, combining simulations of different fidelity, implementing a published calculation, and designing a search (Fig.~\ref{fig:framework}).

\textbf{AnaKickBench.} We ask the agent to fit a closed-form expression for the recoil speed of precessing binary black holes using 2,245 numerical-relativity simulations from the SXS catalog~\citep{Boyle:2019kee,Scheel:2025jct}.
The recoil, or kick, is the speed the remnant black hole acquires because the merger emits gravitational waves unevenly in different directions, and it ranges from zero in symmetric configurations to several thousand kilometers per second~\citep{Gonzalez:2007hi,Campanelli:2007cga,Lousto:2011kp}.
The speed depends nonlinearly on seven inputs: the mass ratio and the three spin components of each black hole~\citep{Campanelli:2007cga,Lousto:2011kp,Varma:2018aht}.
We allow at most 30 fitted constants and score the expression by its median absolute error in $\mathrm{km\,s^{-1}}$ on 620 simulations from held-out binary families.
On this set, the constant predictor scores $272\,\mathrm{km\,s^{-1}}$ and the published fits score $208\,\mathrm{km\,s^{-1}}$, so an error below about $200\,\mathrm{km\,s^{-1}}$ improves on both references.
For context, the numerical-relativity surrogate NRSur7dq4Remnant~\citep{Varma:2018aht,DaRe:2025glj} reaches $60\,\mathrm{km\,s^{-1}}$ on the 394 held-out simulations within its domain.

\textbf{MFSurBench.} We ask the agent to build a fast approximate model, or surrogate, for the dominant component of the gravitational-wave signal from binaries with modest spins aligned or anti-aligned with the orbital angular momentum~\citep{Field:2013cfa,Blackman:2017dfb,Islam:2022laz}.
We provide 434 waveforms from four sources, including the SXS and RIT numerical-relativity catalogs~\citep{Boyle:2019kee,Scheel:2025jct,Healy:2020vre} and two sources based on black-hole perturbation theory~\citep{Rink:2024BHPTNRSur}.
The agent must reconcile the waveform conventions used by the different sources and decide how to combine their predictions across the parameter space~\citep{Islam:2022laz,Rink:2024BHPTNRSur}.
We report the median normalized waveform error $\mathcal{E}$ on 162 numerical-relativity waveforms held out by binary, after minimizing the error over time shift, phase, and sense of rotation.
A perfect match has $\mathcal{E}=0$, and errors near $10^{-3}$ are comparable to that of the worked reduced-basis surrogate supplied with the curated skill, which scores $1.31\times10^{-3}$.

\textbf{BeyondGRBench.} We give the agent three papers that provide ingredients for constructing an inspiral phase deformation and applying it as a test of general relativity (GR)~\citep{Damour:2008gu,Mehta:2022pcn,Cipriani:2026xmx}.
We also provide the GR baseline IMRPhenomXPHM~\citep{Pratten:2020ceb} through LALSuite, a standard gravitational-wave software library\footnote{\url{https://git.ligo.org/lscsoft/lalsuite}}, and ask the agent to implement the phase correction for every waveform mode.
We compare the submitted waveforms with a hidden reference implementation on 200 held-out cases and report the median of $\sqrt{\mathcal{M}/\mathcal{M}_{\rm GR}}$.
Here $\mathcal{M}$ measures the mismatch between the submitted and reference waveforms, and $\mathcal{M}_{\rm GR}$ is the mismatch between the unmodified GR waveform and the same reference.
The unmodified GR waveform scores 1, and our protocol uses scores below 0.1 to identify submissions that closely reproduce the deformation.

\textbf{TemplateBankBench.} We ask the agent to design a search that detects as many gravitational-wave signals as possible at a fixed false-alarm probability~\citep{Roulet:2020wyq,Wadekar:2024zdq}.
The agent chooses up to 32 waveform filters to search noisy data and designs a detection statistic that combines their responses into a single score~\citep{Roulet:2020wyq,Wadekar:2024zdq,Roulet:2024hwz}.
We test the search on hidden signal and noise trials at a false-alarm probability of $10^{-4}$.
We report the fractional loss in sensitive spacetime volume, $1-VT/VT_{\rm oracle}$, where $VT$ measures the search's detection reach integrated over observing time and $VT_{\rm oracle}$ is the benchmark reference.
Zero loss corresponds to oracle performance, the starter submission loses 0.240, and a loss near 0.10 matches the worked statistic supplied with the curated skill, which scores 0.098.

\subsection{Arms}
\label{sec:arms}

In the \textbf{\textit{bare}} arm, we give the agent the task without any benchmark-specific skills.
In the \textbf{\textit{all skills}} arm, we install the curated skills as read-only files that the agent can open during the session.
For \mfsur and \anakick, we test physics guidance and fitting guidance separately and together.
For \beyondgr and \tbank, we also test an added instruction that names the skill or points the agent to the skills directory, respectively.
The \textbf{\textit{skills + loop}} arm adds written instructions, local evaluation and export tools, and a template, with a working first candidate on \mfsur and \tbank.
We ask the agent to write numbered candidates, change one thing at a time, and select a submission using correctness checks and, where available, cross-validation on public data.

To study skill selection, we install the curated skills alongside the 112-skill \gwskills library and compare unprompted loading, a generic reminder, and routing with \jev or CLM.
Before the session, each router answers one yes/no relevance question per skill using the task and the skill's name and description.
We select up to four skills with scores of at least 0.5, or the two highest-scoring skills if none meets the threshold, and name them in the session instructions.

\begin{figure*}
  \centering
  \includegraphics[width=\textwidth]{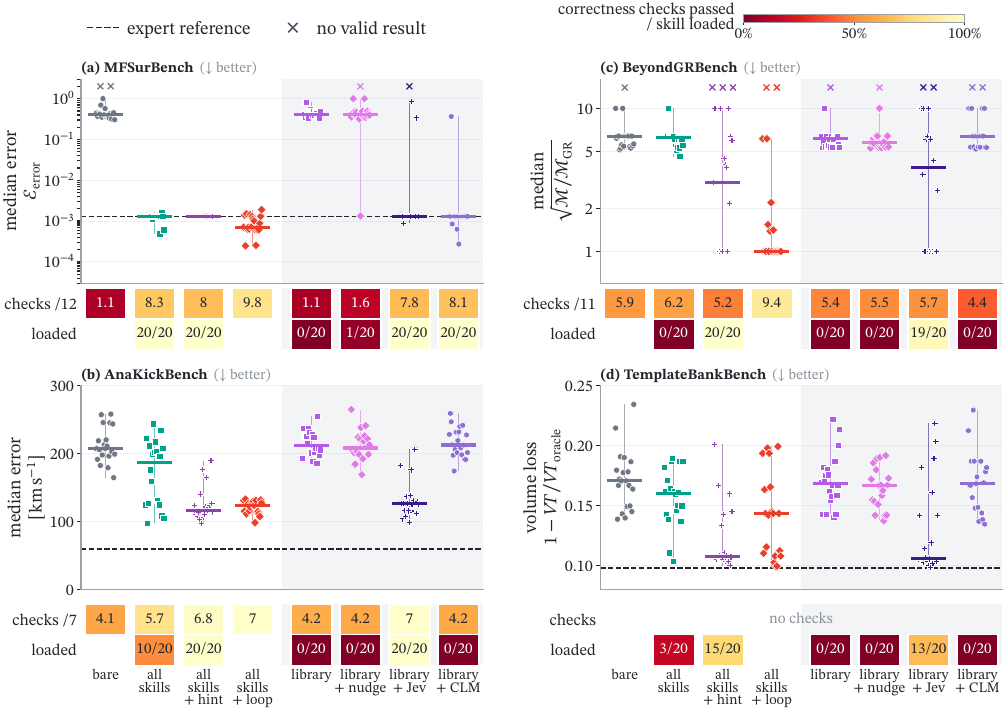}
  \caption{%
    \textbf{How skill access affects loading and performance in Haiku 4.5.}
    We show run scores with markers and medians over valid runs with horizontal bars.
    Crosses mark runs without a valid result, and shading marks conditions with the full skill library.
    We use 20 seeds per condition, except for the skills-plus-loop conditions in (c) and (d), which use five.
    Below each panel, we report the mean number of correctness checks passed over valid runs and, where measured, the fraction of sessions that loaded at least one curated skill.
    In the \textit{all skills + hint} condition, we give the agent a one-line hint on where to find relevant skills and ask it to use them.
    On \mfsur, the two curated skills reduce the median error from 0.41 to $1.3\times10^{-3}$.
    With the full library installed, Haiku loads neither skill in 20 sessions and the median error returns to 0.40, while \jev restores loading in all 20 sessions and recovers the curated-only median error.
    On \anakick, the hint raises loading from 10 to 20 of 20 sessions and lowers the median recoil error from 186 to $117\,\mathrm{km\,s^{-1}}$.
    On \tbank, the hint and \jev routing reduce the median volume loss from 0.171 to about 0.107, close to the expert reference of 0.098.
    More details are in Section~\ref{sec:results}.
  }
  \label{fig:haiku45_arms_four_benches}
\end{figure*}

\subsection{Protocol and scoring}
\label{sec:protocol}

For the gravitational-wave experiments, we run each agent in a fresh sandbox with access to the public task data, a 60-minute time limit, and a \$10 spending cap.
We use Claude Code for the Claude models and a minimal tool-use harness for DeepSeek and Qwen, with the same workspace, permissions, and limits across both harnesses.
Figure~\ref{fig:arms_scores_checks_four_benches} compares eight models using five seeds per model and condition.
We independently score each submission on held-out cases and mark sessions without a scorable submission as invalid.
For Fig.~\ref{fig:arms_scores_checks_four_benches}, we report median errors and mean correctness-check counts over valid sessions.
Appendix~\ref{sec:open_weight_models} extends the \mfsur and \anakick runs for DeepSeek and Qwen to 20 seeds per condition and includes the protocol scores assigned to invalid submissions in the error medians.
The correctness checks include physical constraints on recoil and recovery of the GR limit, while the \tbank requirements determine whether a submission is valid.
We specify each experimental condition before its first run and freeze the data, skills, and scorers by hash.

We use the session transcript to identify skill loading, counting a skill as loaded when the agent calls the Skill tool for it or reads its \code{SKILL.md} file.
For the SkillsBench loading study, we keep the needed skills installed, vary the number of distractor skills, and run one Haiku 4.5 session per task and condition with an eight-minute time limit and a \$2 spending cap.

\section{Results}
\label{sec:results}

\subsection{Curated skills bring weaker models closer to frontier performance}
\label{sec:curated_skill_results}

We find the largest gains on \mfsur (Fig.~\ref{fig:arms_scores_checks_four_benches}a), where both curated skills reduce the median errors of the three Claude 4.5 models by factors of 220--320.
Haiku 4.5 and Sonnet 4.5 reach $1.31\times10^{-3}$ and $1.32\times10^{-3}$, respectively, matching the $1.3\times10^{-3}$ median error of Opus 5.5 with the task alone.
With both skills, six of the eight models score within 1\% of the expert reference.
For Sonnet 5.5, this represents a loss in accuracy: its median error rises from $2.9\times10^{-4}$ with the task alone to $1.31\times10^{-3}$ with both skills.
With the validation loop, Haiku 4.5 improves further to $7.0\times10^{-4}$, starting from the expert reference supplied in the template.

The gains vary across the other three tasks.
On \anakick, both skills reduce Haiku 4.5's median recoil error from 206 to $127\,\mathrm{km\,s^{-1}}$, still above the reference of $60\,\mathrm{km\,s^{-1}}$.
On \beyondgr, DeepSeek's median score falls from 5.5 with the task alone to $9.5\times10^{-4}$ when we provide the skill and name it in the prompt.
On \tbank, when we direct agents to the skills directory, six models reach median volume losses of 0.097--0.108, close to the expert reference of 0.098.
Appendix~\ref{sec:open_weight_models} reports the extended 20-seed runs for DeepSeek V4.1 Flash and Qwen3.8 27B on \mfsur and \anakick, including how curated skills and the validation loop affect held-out errors and submission validity.

We also find that agents pass more correctness checks with skills and the validation loop.
On \mfsur, Haiku 4.5 passes a mean of 1.5 of 12 checks with the task alone, 8.0 with both skills, and 10.0 with the loop, which lets the agent run those checks locally.
On \beyondgr, the Claude models pass a mean of 9--11 of 11 checks with the loop, yet several submissions still return the plain general-relativistic waveform, which scores 1.
The local checks can verify the interface and the general-relativistic limit, while the held-out comparison shows whether the agent has recovered the beyond-GR correction.

We also observe gains with Gemini on \mfsur, where the surrogate skill lowers the median error for Gemini 3.8 Flash at both reasoning-effort settings and the validation loop increases the mean number of physics checks passed (Appendix~\ref{sec:gemini_mfsur}).

\begin{figure*}[!htbp]
  \centering
  \includegraphics[width=0.9\textwidth]{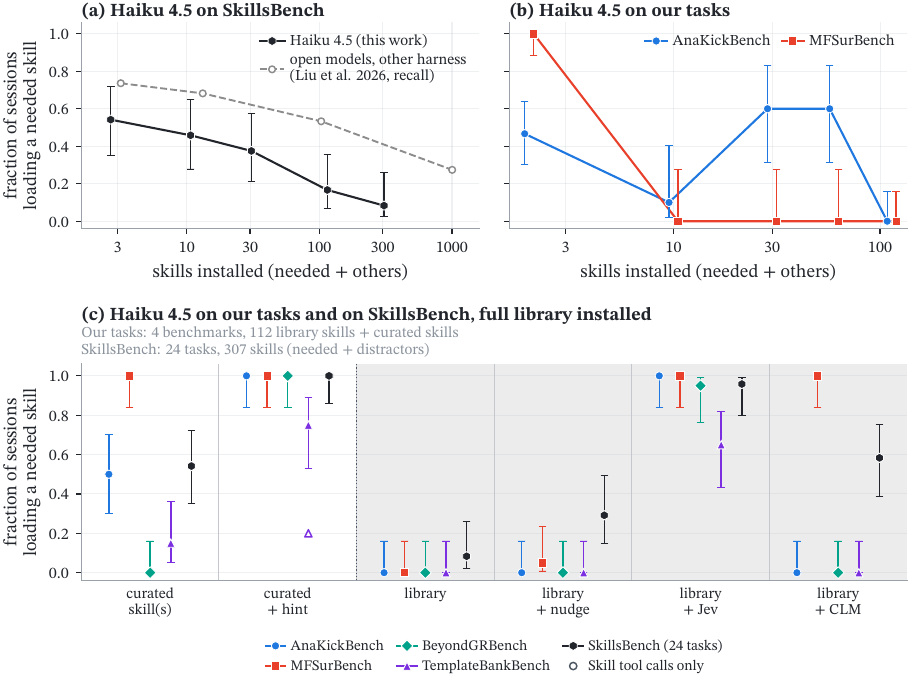}
  \caption{%
    \textbf{Skill loading declines as libraries grow and recovers with \jev routing.}
    We show the fraction of Claude Haiku 4.5 sessions in which the
    agent loads at least one task-relevant skill, either by calling
    the Skill tool or by reading its \code{SKILL.md} file.
    Error bars show Wilson 95\% confidence intervals.
    \textbf{(a)} On SkillsBench, we find that Haiku loads a relevant
    skill less often as the number of installed skills increases.
    For comparison, the gray dashed curve shows the skill recall
    reported by Liu et al.~\citep{Liu2026LostImplicitRouting} for
    open-weight models in a different harness.
    \textbf{(b)} We add library skills alongside the two curated
    skills for \mfsur and \anakick. On \mfsur, Haiku loads a curated
    skill in all 30 sessions with only the two curated skills
    installed. After we add eight other skills, it loads neither
    skill in any of the 30 sessions. Loading on \anakick varies
    with library size and falls to zero with the full library.
    \textbf{(c)} We compare pointers, nudges, and routing on four
    gravitational-wave benchmarks and 24 SkillsBench tasks.
    In the shaded conditions, we install 112 library skills
    alongside the curated skills for the gravitational-wave tasks
    and 307 skills in total for SkillsBench. With \jev, we find
    that Haiku loads a relevant skill in 13--20 of 20 sessions
    per gravitational-wave benchmark and in 23 of 24 SkillsBench
    sessions. With CLM, loading recovers on \mfsur alone among
    the four gravitational-wave benchmarks, and Haiku loads a
    relevant skill in 14 of 24 SkillsBench sessions. The open
    triangle in (c) counts only Skill tool calls.
    More details are in Section~\ref{sec:results}.%
    }
  \label{fig:skill_loading}
\end{figure*}

\subsection{The full skill library erases the gains obtained from curated skills}
\label{sec:skill_library_results}

As scientific workflows grow, we expect agents to draw on larger libraries of skills for modeling, analysis, and validation.
Prior work shows that language-model agents retrieve fewer relevant skills as the number of available skills grows~\citep{Liu2026LostImplicitRouting,Song2026SkillShadowing}.
We ask whether this drop in loading also erases the gains we measure on held-out scientific tasks.
In Fig.~\ref{fig:haiku45_arms_four_benches}, we compare Claude Haiku 4.5 with access to the curated skills alone and with the same skills installed alongside 112 other skills.
We use 20 sessions per completed condition, except for the skills-plus-loop runs on \beyondgr and \tbank, for which we report five.

On \mfsur, Haiku loads at least one curated skill in all 20 sessions when only the two curated skills are installed, and its median error falls from 0.41 to $1.31\times10^{-3}$.
With the full library installed, Haiku loads neither skill in any of the 20 sessions, and the median error returns to 0.40.
The mean number of correctness checks passed also returns to the bare value of 1.1 out of 12, down from 8.3 with the curated skills alone.
On \anakick, loading drops from 10 of 20 sessions to zero, and the median recoil error rises from 186 to $212\,\mathrm{km\,s^{-1}}$, close to the bare result of $207\,\mathrm{km\,s^{-1}}$.
The ongoing full-library runs on \beyondgr and \tbank show a similar pattern.

Haiku can also overlook a skill when it is the only one available.
In the curated-only condition, Haiku loads the skill in none of 20 sessions on \beyondgr and in 3 of 20 on \tbank.

\subsection{Routing skills with the \jev decision model restores their benefits}
\label{sec:skill_routing_results}

We first test whether a one-line hint helps Haiku use the curated skills already installed.
On \anakick, a generic hint doubles loading from 10 to 20 of 20 sessions and lowers the median recoil error from 186 to $117\,\mathrm{km\,s^{-1}}$, compared with $124\,\mathrm{km\,s^{-1}}$ with the validation loop.
The same skills are installed in both the curated-only and hint conditions, suggesting that getting Haiku to open them was an important part of improving performance.
On \beyondgr, naming the skill raises loading from zero to 20 of 20 sessions and lowers the median score from 6.27 to 3.05.
On \tbank, directing Haiku to the skills directory raises loading from 3 to 15 of 20 sessions and lowers the median volume loss from 0.160 to 0.108, near the expert reference of 0.098.

Writing a hint that names the relevant skills requires knowing which ones the task needs.
To automate that choice as the library grows, we pair Haiku with the \jev decision model, which selects skills from the full library before the session.
With \jev, Haiku loads a curated skill in all 20 sessions on both \mfsur and \anakick.
It recovers the curated-only median error of $1.31\times10^{-3}$ on \mfsur and reaches a median recoil error of $126\,\mathrm{km\,s^{-1}}$ on \anakick, compared with 186 with only the curated skills and 117 with the hint.
On \beyondgr and \tbank, Haiku loads a curated skill in 19 and 13 of 20 sessions, respectively, with median scores of 3.89 and 0.106.
The \beyondgr median remains above 1, the score of the unmodified general-relativistic waveform.

We also test CLM and find that it recovers the benefit of curated skills on fewer tasks than \jev.
On \mfsur, CLM names a curated skill, Haiku loads it in all 20 sessions, and the median error matches the result with \jev.
On the other three tasks, CLM names no curated skill, Haiku loads none, and the median scores remain close to the bare values.

\subsection{Beyond gravitational-wave research: \jev restores skill loading on SkillsBench}
\label{sec:skill_loading_results}

We repeat the library-size experiment on SkillsBench to test whether the decline in skill loading extends beyond gravitational-wave tasks (Fig.~\ref{fig:skill_loading}).
In this analysis, we run Claude Haiku 4.5 once per task and condition on 24 SkillsBench tasks.
The fraction of sessions that load at least one needed skill falls from 13 of 24 (54\%) with only the needed skills installed (2.7 per task on average) to 2 of 24 (8\%) with all 307 skills installed.
A paired McNemar test gives $p=0.001$ for this comparison.
Liu et al.~\citep{Liu2026LostImplicitRouting} report a similar decline in skill recall, from 0.74 to 0.27 as the library grows from 3 to 1003 skills, using open-weight models and a different harness.
We see a similar decline on our benchmarks.
On \mfsur, Haiku loads a curated skill in all 30 sessions with only the two curated skills installed, and in none at any tested library size from 10 to 114 skills.
On \anakick, loading falls from 47\% with two skills installed to zero of 20 sessions with the full library.

We then pair Haiku with the \jev decision model to select relevant skills before each session.
With all 307 SkillsBench skills installed, Haiku loads a needed skill in 23 of 24 sessions with \jev, up from 2 of 24 without routing ($p\simeq10^{-6}$).
A generic reminder raises loading to 7 of 24 sessions ($p=0.06$), and routing with CLM raises it to 14 of 24.
For comparison, when only the needed skills are installed and we identify them explicitly in the prompt, Haiku loads a needed skill in all 24 sessions.
With the full SkillsBench library and no routing, Haiku opens an average of 0.04 unrelated skills per session.
When a router names additional unrelated skills, Haiku opens about one per session.
This suggests that larger libraries lead Haiku to skip loading altogether, while the skills a router selects influence what the agent opens.

\section{Concluding Remarks}
\label{sec:conclusion}

With \gwskills, we extend our agentic AI framework for gravitational-wave astronomy by packaging expert workflows for reuse alongside the research tasks and evaluations in \gwbenchmarks and the waveform modeling and validation workflow in \gwagent.
Prior work shows that task-specific skills can help smaller models approach the performance of larger models on benchmark tasks~\citep{Li2026SkillsBench,Dang2026SKILLER}.
We find that task-specific guidance can narrow the performance gap between smaller and frontier models on scientific tasks evaluated with held-out data.
Our experiments with Gemini and open-weight models show that curated skills and validation can improve scientific task performance across model families (Appendices~\ref{sec:gemini_mfsur} and~\ref{sec:open_weight_models}).
For researchers and institutions with limited access to frontier models, these workflows offer a way to improve scientific results with models they can more readily use.

Our library experiments are consistent with reports that agents load relevant skills less often as libraries grow and that explicit selection can help~\citep{Liu2026LostImplicitRouting,Song2026SkillShadowing}.
On our gravitational-wave tasks, we find that this decline can erase gains in held-out accuracy and that pairing the agent with the \jev decision model recovers much of the benefit.
We also observe the decline and recovery in skill loading on SkillsBench, which shows that the selection problem extends beyond gravitational-wave astronomy.
Whether restoring skill loading leads to better scientific outputs in other fields remains open.

An important next step is to test routing in longer scientific workflows, where the skills an agent needs may change after it evaluates an intermediate result.
Such evaluations should follow the work through to the final scientific output so we can determine when better skill selection leads to a result that researchers can use.

\begin{ack}
Computational resources were provided by Purdue Anvil through ACCESS award PHY260280, the NAIRR Pilot through award NAIRR260298, and Stampede3 at the Texas Advanced Computing Center (TACC) through allocation AST26023.
D.W. gratefully acknowledges the Texas Advanced Computing Center (TACC) at The University of Texas at Austin for providing computational resources under allocations PHY26026 and PHY26029, and the computing staff of the Institute for Advanced Study for their support.
D.W. also acknowledges support in the form of complimentary academic subscriptions from OpenAI (ChatGPT for Academic Researchers) and Anthropic (Claude for Scientists).
\end{ack}

\bibliographystyle{unsrtnat}
\bibliography{bibliography}

@article{chan2024mlebench,
  author  = {Chan, Jun Shern and others},
  title   = {{MLE-bench}: Evaluating Machine Learning Agents on Machine Learning Engineering},
  journal = {arXiv preprint arXiv:2410.07095},
  year    = {2024},
}

@article{chen2024scienceagentbench,
  author  = {Chen, Ziru and others},
  title   = {{ScienceAgentBench}: Toward Rigorous Assessment of Language Agents for Data-Driven Scientific
             Discovery},
  journal = {arXiv preprint arXiv:2410.05080},
  year    = {2024},
}

@article{starace2025paperbench,
  author  = {Starace, Giulio and others},
  title   = {{PaperBench}: Evaluating {AI}'s Ability to Replicate {AI} Research},
  journal = {arXiv preprint arXiv:2504.01848},
  year    = {2025},
}

@inproceedings{Wang2025AutomatedAD,
  title={Automated Algorithmic Discovery for Scientific Computing through LLM-Guided Evolutionary Search: A Case Study in Gravitational-Wave Detection},
  author={He Wang and Liang Zeng},
  year={2025},
  url={https://api.semanticscholar.org/CorpusID:280526796}
}

@Article{Ting2025EgentAA,
 author = {Yuan-Sen Ting and Serat Saad and Fan Liu and Yuting Shen},
 booktitle = {The Open Journal of Astrophysics},
 journal = {The Open Journal of Astrophysics},
 title = {Egent: An Autonomous Agent for Equivalent Width Measurement},
 year = {2025}
}

@Article{Xu2025OpenSP,
 author = {Licong Xu and M. Sarkar and A. Lonappan and {\'I}. Zubeldia and Pablo Villanueva-Domingo and Santiago Casas and Christian Fidler and Chetana Amancharla and Ujjwal Tiwari and Adrian Bayer and Chadi Ait Ekioui and Miles D. Cranmer and Adrian Dimitrov and J. Fergusson and Kahaan Gandhi and Sven Krippendorf and Andrew Laverick and J. Lesgourgues and Antony Lewis and Thomas Meier and B. Sherwin and K. Surrao and F. Villaescusa-Navarro and Chi Wang and Xueqing Xu and B. Bolliet},
 booktitle = {arXiv.org},
 journal = {ArXiv},
 title = {Open Source Planning \& Control System with Language Agents for Autonomous Scientific Discovery},
 volume = {abs/2507.07257},
 year = {2025}
}

@Article{Gandhi2025EnhancingAA,
 author = {Kahaan Gandhi and B. Bolliet and {\'I}. Zubeldia},
 booktitle = {arXiv.org},
 journal = {ArXiv},
 title = {Enhancing Agentic Autonomous Scientific Discovery with Vision-Language Model Capabilities},
 volume = {abs/2511.14631},
 year = {2025}
}

@article{Blackman:2017dfb,
    author = "Blackman, Jonathan and Field, Scott E. and Scheel, Mark A. and Galley, Chad R. and Hemberger, Daniel A. and Schmidt, Patricia and Smith, Rory",
    title = "{A Surrogate Model of Gravitational Waveforms from Numerical Relativity Simulations of Precessing Binary Black Hole Mergers}",
    eprint = "1701.00550",
    archivePrefix = "arXiv",
    primaryClass = "gr-qc",
    doi = "10.1103/PhysRevD.95.104023",
    journal = "Phys. Rev. D",
    volume = "95",
    number = "10",
    pages = "104023",
    year = "2017"
}

@article{Campanelli:2007cga,
    author = "Campanelli, Manuela and Lousto, Carlos O. and Zlochower, Yosef and Merritt, David",
    title = "{Maximum gravitational recoil}",
    eprint = "gr-qc/0702133",
    archivePrefix = "arXiv",
    doi = "10.1103/PhysRevLett.98.231102",
    journal = "Phys. Rev. Lett.",
    volume = "98",
    pages = "231102",
    year = "2007"
}

@ARTICLE{Novikov2025AlphaEvolve,
       author = {{Novikov}, Alexander and {Vu}, Ngan and {Eisenberger}, Marvin and {Dupont}, Emilien and {Huang}, Po-Sen and {Wagner}, Adam Zsolt and {Shirobokov}, Sergey and {Kozlovskii}, Boris and {Ruiz}, Francisco J. R. and {Mehrabian}, Abbas and {Kumar}, M. Pawan and {See}, Abigail and {Chaudhuri}, Swarat and {Holland}, George and {Davies}, Alex and {Nowozin}, Sebastian and {Kohli}, Pushmeet and {Balog}, Matej and {Google DeepMind}},
        title = "{AlphaEvolve: A coding agent for scientific and algorithmic discovery}",
      journal = {arXiv e-prints},
         year = 2025,
        month = jun,
          eid = {arXiv:2506.13131},
        pages = {arXiv:2506.13131},
          doi = {10.48550/arXiv.2506.13131},
archivePrefix = {arXiv},
       eprint = {2506.13131},
 primaryClass = {cs.AI}
}

@article{Field:2013cfa,
    author = "Field, Scott E. and Galley, Chad R. and Hesthaven, Jan S. and Kaye, Jason and Tiglio, Manuel",
    title = "{Fast prediction and evaluation of gravitational waveforms using surrogate models}",
    eprint = "1308.3565",
    archivePrefix = "arXiv",
    primaryClass = "gr-qc",
    doi = "10.1103/PhysRevX.4.031006",
    journal = "Phys. Rev. X",
    volume = "4",
    number = "3",
    pages = "031006",
    year = "2014"
}

@article{VillaescusaNavarro2025TheDP,
  title={The Denario project: Deep knowledge AI agents for scientific discovery},
  author={Francisco Villaescusa-Navarro and others},
  journal={ArXiv},
  year={2025},
  volume={abs/2510.26887},
  url={https://api.semanticscholar.org/CorpusID:282719399}
}

@article{Gonzalez:2007hi,
    author = "Gonzalez, J. A. and Hannam, M. D. and Sperhake, U. and Bruegmann, Bernd and Husa, S.",
    title = "{Supermassive recoil velocities for binary black-hole mergers with antialigned spins}",
    eprint = "gr-qc/0702052",
    archivePrefix = "arXiv",
    doi = "10.1103/PhysRevLett.98.231101",
    journal = "Phys. Rev. Lett.",
    volume = "98",
    pages = "231101",
    year = "2007"
}

@article{Islam:2022laz,
    author = "Islam, Tousif and Field, Scott E. and Hughes, Scott A. and Khanna, Gaurav and Varma, Vijay and Giesler, Matthew and Scheel, Mark A. and Kidder, Lawrence E. and Pfeiffer, Harald P.",
    title = "{Surrogate model for gravitational wave signals from nonspinning, comparable-to large-mass-ratio black hole binaries built on black hole perturbation theory waveforms calibrated to numerical relativity}",
    eprint = "2204.01972",
    archivePrefix = "arXiv",
    primaryClass = "gr-qc",
    doi = "10.1103/PhysRevD.106.104025",
    journal = "Phys. Rev. D",
    volume = "106",
    number = "10",
    pages = "104025",
    year = "2022"
}

@article{Lousto:2011kp,
    author = "Lousto, Carlos O. and Zlochower, Yosef",
    title = "{Hangup Kicks: Still Larger Recoils by Partial Spin/Orbit Alignment of Black-Hole Binaries}",
    eprint = "1108.2009",
    archivePrefix = "arXiv",
    primaryClass = "gr-qc",
    doi = "10.1103/PhysRevLett.107.231102",
    journal = "Phys. Rev. Lett.",
    volume = "107",
    pages = "231102",
    year = "2011"
}

@article{Pratten:2020ceb,
    author = "Pratten, Geraint and others",
    title = "{Computationally efficient models for the dominant and subdominant harmonic modes of precessing binary black holes}",
    eprint = "2004.06503",
    archivePrefix = "arXiv",
    primaryClass = "gr-qc",
    doi = "10.1103/PhysRevD.103.104056",
    journal = "Phys. Rev. D",
    volume = "103",
    number = "10",
    pages = "104056",
    year = "2021"
}

@article{Roulet:2020wyq,
    author = "Roulet, Javier and Venumadhav, Tejaswi and Zackay, Barak and Dai, Liang and Zaldarriaga, Matias",
    title = "{Binary Black Hole Mergers from LIGO/Virgo O1 and O2: Population Inference Combining Confident and Marginal Events}",
    eprint = "2008.07014",
    archivePrefix = "arXiv",
    primaryClass = "astro-ph.HE",
    doi = "10.1103/PhysRevD.102.123022",
    journal = "Phys. Rev. D",
    volume = "102",
    number = "12",
    pages = "123022",
    year = "2020"
}

@article{Varma:2018aht,
    author = "Varma, Vijay and Gerosa, Davide and Stein, Leo C. and H\'ebert, Fran\c{c}ois and Zhang, Hao",
    title = "{High-accuracy mass, spin, and recoil predictions of generic black-hole merger remnants}",
    eprint = "1809.09125",
    archivePrefix = "arXiv",
    primaryClass = "gr-qc",
    doi = "10.1103/PhysRevLett.122.011101",
    journal = "Phys. Rev. Lett.",
    volume = "122",
    number = "1",
    pages = "011101",
    year = "2019"
}

@article{Healy:2020vre,
    author = "Healy, James and Lousto, Carlos O.",
    title = "{Third RIT binary black hole simulations catalog}",
    eprint = "2007.07910",
    archivePrefix = "arXiv",
    primaryClass = "gr-qc",
    doi = "10.1103/PhysRevD.102.104018",
    journal = "Phys. Rev. D",
    volume = "102",
    number = "10",
    pages = "104018",
    year = "2020"
}

@article{Boyle:2019kee,
    author = "Boyle, Michael and others",
    title = "{The SXS Collaboration catalog of binary black hole simulations}",
    eprint = "1904.04831",
    archivePrefix = "arXiv",
    primaryClass = "gr-qc",
    doi = "10.1088/1361-6382/ab34e2",
    journal = "Class. Quant. Grav.",
    volume = "36",
    number = "19",
    pages = "195006",
    year = "2019"
}

@article{Roulet:2024hwz,
    author = "Roulet, Javier and Mushkin, Jonathan and Wadekar, Digvijay and Venumadhav, Tejaswi and Zackay, Barak and Zaldarriaga, Matias",
    title = "{Fast marginalization algorithm for optimizing gravitational wave detection, parameter estimation, and sky localization}",
    eprint = "2404.02435",
    archivePrefix = "arXiv",
    primaryClass = "gr-qc",
    doi = "10.1103/PhysRevD.110.044010",
    journal = "Phys. Rev. D",
    volume = "110",
    number = "4",
    pages = "044010",
    year = "2024"
}

@article{Wadekar:2024zdq,
    author = "Wadekar, Digvijay and Venumadhav, Tejaswi and Roulet, Javier and Mehta, Ajit Kumar and Zackay, Barak and Mushkin, Jonathan and Zaldarriaga, Matias",
    title = "{New search pipeline for gravitational waves with higher-order modes using mode-by-mode filtering}",
    eprint = "2405.17400",
    archivePrefix = "arXiv",
    primaryClass = "gr-qc",
    doi = "10.1103/PhysRevD.110.044063",
    journal = "Phys. Rev. D",
    volume = "110",
    number = "4",
    pages = "044063",
    year = "2024"
}

@article{Scheel:2025jct,
    author = "Scheel, Mark A. and others",
    title = "{The SXS Collaboration's third catalog of binary black hole simulations}",
    eprint = "2505.13378",
    archivePrefix = "arXiv",
    primaryClass = "gr-qc",
    month = "5",
    year = "2025"
}

@article{Ple26_Madagents,
    author = "Plehn, Tilman and Schiller, Daniel and Schmal, Nikita",
    title = "{MadAgents}",
    eprint = "2601.21015",
    archivePrefix = "arXiv",
    primaryClass = "hep-ph",
    month = "1",
    year = "2026"
}

@ARTICLE{Muk26_MARVEL,
       author = {{Mukund}, Nikhil and {Luo}, Yifang and {Zhang}, Fan and {Barsotti}, Lisa and {Katsavounidis}, Erik},
        title = "{MARVEL: A Multi Agent-based Research Validator and Enabler using Large Language Models}",
      journal = {arXiv e-prints},
         year = 2026,
        month = jan,
          eid = {arXiv:2601.03436},
        pages = {arXiv:2601.03436},
          doi = {10.48550/arXiv.2601.03436},
archivePrefix = {arXiv},
       eprint = {2601.03436},
 primaryClass = {astro-ph.IM},
       adsurl = {https://ui.adsabs.harvard.edu/abs/2026arXiv260103436M}
}

@ARTICLE{Kob25_Gravity_Bench,
       author = {{Koblischke}, Nolan and {Jang}, Hyunseok and {Menou}, Kristen and {Ali-Dib}, Mohamad},
        title = "{Gravity-Bench-v1: A Benchmark on Gravitational Physics Discovery for Agents}",
      journal = {arXiv e-prints},
         year = 2025,
        month = jan,
          eid = {arXiv:2501.18411},
        pages = {arXiv:2501.18411},
          doi = {10.48550/arXiv.2501.18411},
archivePrefix = {arXiv},
       eprint = {2501.18411},
 primaryClass = {cs.AI},
       adsurl = {https://ui.adsabs.harvard.edu/abs/2025arXiv250118411K}
}

@ARTICLE{2022arXiv221003629Y,
       author = {{Yao}, Shunyu and {Zhao}, Jeffrey and {Yu}, Dian and {Du}, Nan and {Shafran}, Izhak and {Narasimhan}, Karthik and {Cao}, Yuan},
        title = "{ReAct: Synergizing Reasoning and Acting in Language Models}",
      journal = {arXiv e-prints},
         year = 2022,
        month = oct,
          eid = {arXiv:2210.03629},
        pages = {arXiv:2210.03629},
          doi = {10.48550/arXiv.2210.03629},
archivePrefix = {arXiv},
       eprint = {2210.03629},
 primaryClass = {cs.CL},
       adsurl = {https://ui.adsabs.harvard.edu/abs/2022arXiv221003629Y}
}

@ARTICLE{2023arXiv230204761S,
       author = {{Schick}, Timo and {Dwivedi-Yu}, Jane and {Dess{\`\i}}, Roberto and {Raileanu}, Roberta and {Lomeli}, Maria and {Zettlemoyer}, Luke and {Cancedda}, Nicola and {Scialom}, Thomas},
        title = "{Toolformer: Language Models Can Teach Themselves to Use Tools}",
      journal = {arXiv e-prints},
         year = 2023,
        month = feb,
          eid = {arXiv:2302.04761},
        pages = {arXiv:2302.04761},
          doi = {10.48550/arXiv.2302.04761},
archivePrefix = {arXiv},
       eprint = {2302.04761},
 primaryClass = {cs.CL},
       adsurl = {https://ui.adsabs.harvard.edu/abs/2023arXiv230204761S}
}

@ARTICLE{2023arXiv231006770J,
       author = {{Jimenez}, Carlos E. and {Yang}, John and {Wettig}, Alexander and {Yao}, Shunyu and {Pei}, Kexin and {Press}, Ofir and {Narasimhan}, Karthik},
        title = "{SWE-bench: Can Language Models Resolve Real-World GitHub Issues?}",
      journal = {arXiv e-prints},
         year = 2023,
        month = oct,
          eid = {arXiv:2310.06770},
        pages = {arXiv:2310.06770},
          doi = {10.48550/arXiv.2310.06770},
archivePrefix = {arXiv},
       eprint = {2310.06770},
 primaryClass = {cs.CL},
       adsurl = {https://ui.adsabs.harvard.edu/abs/2023arXiv231006770J}
}

@ARTICLE{2023arXiv230516291W,
       author = {{Wang}, Guanzhi and {Xie}, Yuqi and {Jiang}, Yunfan and {Mandlekar}, Ajay and {Xiao}, Chaowei and {Zhu}, Yuke and {Fan}, Linxi and {Anandkumar}, Anima},
        title = "{Voyager: An Open-Ended Embodied Agent with Large Language Models}",
      journal = {arXiv e-prints},
         year = 2023,
        month = may,
          eid = {arXiv:2305.16291},
        pages = {arXiv:2305.16291},
          doi = {10.48550/arXiv.2305.16291},
archivePrefix = {arXiv},
       eprint = {2305.16291},
 primaryClass = {cs.AI},
       adsurl = {https://ui.adsabs.harvard.edu/abs/2023arXiv230516291W}
}

@ARTICLE{2024arXiv240806292L,
       author = {{Lu}, Chris and {Lu}, Cong and {Tjarko Lange}, Robert and {Foerster}, Jakob and {Clune}, Jeff and {Ha}, David},
        title = "{The AI Scientist: Towards Fully Automated Open-Ended Scientific Discovery}",
      journal = {arXiv e-prints},
         year = 2024,
        month = aug,
          eid = {arXiv:2408.06292},
        pages = {arXiv:2408.06292},
          doi = {10.48550/arXiv.2408.06292},
archivePrefix = {arXiv},
       eprint = {2408.06292},
 primaryClass = {cs.AI},
       adsurl = {https://ui.adsabs.harvard.edu/abs/2024arXiv240806292L}
}

@article{Islam:2026ona,
    author = "Islam, Tousif and Wadekar, Digvijay and Zhou, Zihan",
    title = "{gwBenchmarks: Stress-Testing LLM Agents on High-Precision Gravitational Wave Astronomy}",
    eprint = "2605.11269",
    archivePrefix = "arXiv",
    primaryClass = "gr-qc",
    month = "5",
    year = "2026"
}

@article{Gottweis2025CoScientist,
  author        = {Gottweis, Juraj and Weng, Wei-Hung and Daryin, Alexander and Tu, Tao and Sirkovic, Petar and others},
  title         = {Accelerating scientific discovery with {Co-Scientist}},
  journal       = {Nature},
  year          = {2026},
  doi           = {10.1038/s41586-026-10644-y},
  eprint        = {2502.18864},
  archivePrefix = {arXiv},
  primaryClass  = {cs.AI}
}

@article{Boiko2023Emergent,
  author        = {Boiko, Daniil A. and MacKnight, Robert and Gomes, Gabe},
  title         = {Emergent autonomous scientific research capabilities of large language models},
  journal       = {arXiv e-prints},
  eprint        = {2304.05332},
  archivePrefix = {arXiv},
  primaryClass  = {physics.chem-ph},
  year          = {2023}
}

@article{Huang2023MLAgentBench,
  author        = {Huang, Qian and Vora, Jian and Liang, Percy and Leskovec, Jure},
  title         = {{MLAgentBench}: Evaluating Language Agents on Machine Learning Experimentation},
  journal       = {arXiv e-prints},
  eprint        = {2310.03302},
  archivePrefix = {arXiv},
  primaryClass  = {cs.LG},
  year          = {2023}
}

@article{Siegel2024COREBench,
  author        = {Siegel, Zachary S. and Kapoor, Sayash and Nadgir, Nitya and Stroebl, Benedikt and Narayanan, Arvind},
  title         = {{CORE-Bench}: Fostering the Credibility of Published Research Through a Computational Reproducibility Agent Benchmark},
  journal       = {arXiv e-prints},
  eprint        = {2409.11363},
  archivePrefix = {arXiv},
  primaryClass  = {cs.CL},
  year          = {2024}
}

@misc{Anthropic2025AgentSkills,
  author       = {{Anthropic}},
  title        = {Equipping agents for the real world with {Agent Skills}},
  howpublished = {\url{https://www.anthropic.com/engineering/equipping-agents-for-the-real-world-with-agent-skills}},
  year         = {2025},
  note         = {Engineering blog post, October 2025}
}

@article{Li2026SkillsBench,
  author        = {Li, Xiangyi and Liu, Yimin and Chen, Wenbo and You, Bingran and Di, Zonglin and others},
  title         = {{SkillsBench}: Benchmarking How Well Agent Skills Work Across Diverse Tasks},
  journal       = {arXiv e-prints},
  eprint        = {2602.12670},
  archivePrefix = {arXiv},
  primaryClass  = {cs.AI},
  year          = {2026}
}

@article{Cheng2026SkillUtility,
  author        = {Cheng, Yu and Zhao, Dehai and Liu, Zhongxin and Huang, Qing and Xing, Zhenchang and others},
  title         = {An Empirical Study of Agent Skills' Downstream Utility},
  journal       = {arXiv e-prints},
  eprint        = {2610.08875},
  archivePrefix = {arXiv},
  primaryClass  = {cs.AI},
  year          = {2026}
}

@article{Liu2026LostImplicitRouting,
  author        = {Liu, Jinlin and Chen, Wei and Zhang, Xiaojin},
  title         = {Lost in Implicit Routing: How {LLM} Agents Fail to Load Relevant Skills at Scale},
  journal       = {arXiv e-prints},
  eprint        = {2610.18522},
  archivePrefix = {arXiv},
  primaryClass  = {cs.AI},
  year          = {2026}
}

@article{Song2026SkillShadowing,
  author        = {Song, Hongwen and Wei, Song},
  title         = {More Skills, Worse Agents? Skill Shadowing Degrades Performance When Expanding Skill Libraries},
  journal       = {arXiv e-prints},
  eprint        = {2605.24050},
  archivePrefix = {arXiv},
  primaryClass  = {cs.SE},
  year          = {2026}
}

@article{Qin2023ToolLLM,
  author        = {Qin, Yujia and Liang, Shihao and Ye, Yining and Zhu, Kunlun and Yan, Lan and others},
  title         = {{ToolLLM}: Facilitating Large Language Models to Master 16000+ Real-world {APIs}},
  journal       = {arXiv e-prints},
  eprint        = {2307.16789},
  archivePrefix = {arXiv},
  primaryClass  = {cs.AI},
  year          = {2023}
}

@article{Patil2023Gorilla,
  author        = {Patil, Shishir G. and Zhang, Tianjun and Wang, Xin and Gonzalez, Joseph E.},
  title         = {Gorilla: Large Language Model Connected with Massive {APIs}},
  journal       = {arXiv e-prints},
  eprint        = {2305.15334},
  archivePrefix = {arXiv},
  primaryClass  = {cs.CL},
  year          = {2023}
}

@article{Tsoumakas2007Multilabel,
  author  = {Tsoumakas, Grigorios and Katakis, Ioannis},
  title   = {Multi-Label Classification: An Overview},
  journal = {International Journal of Data Warehousing and Mining},
  volume  = {3},
  number  = {3},
  pages   = {1--13},
  year    = {2007}
}

@article{Zhu2026JevAgentHarness,
  author        = {Zhu, Kunlun and Feng, Tao and Han, Xu and Wang, Heng and Yang, Ling and others},
  title         = {{JevAgentHarness}: Benchmarking, Deploying and Training Decision Models That Share Control with {LLMs}},
  journal       = {arXiv e-prints},
  eprint        = {2610.21412},
  archivePrefix = {arXiv},
  primaryClass  = {cs.AI},
  year          = {2026}
}

@article{Shinn2023Reflexion,
  author        = {Shinn, Noah and Cassano, Federico and Berman, Edward and Gopinath, Ashwin and Narasimhan, Karthik and Yao, Shunyu},
  title         = {Reflexion: Language Agents with Verbal Reinforcement Learning},
  journal       = {arXiv e-prints},
  eprint        = {2303.11366},
  archivePrefix = {arXiv},
  primaryClass  = {cs.AI},
  year          = {2023}
}

@article{Madaan2023SelfRefine,
  author        = {Madaan, Aman and Tandon, Niket and Gupta, Prakhar and Hallinan, Skyler and Gao, Luyu and others},
  title         = {Self-Refine: Iterative Refinement with Self-Feedback},
  journal       = {arXiv e-prints},
  eprint        = {2303.17651},
  archivePrefix = {arXiv},
  primaryClass  = {cs.CL},
  year          = {2023}
}

@article{Mehta:2022pcn,
    author = "Mehta, Ajit Kumar and Buonanno, Alessandra and Cotesta, Roberto and Ghosh, Abhirup and Sennett, Noah and Steinhoff, Jan",
    title = "{Tests of general relativity with gravitational-wave observations using a flexible theory-independent method}",
    eprint = "2203.13937",
    archivePrefix = "arXiv",
    primaryClass = "gr-qc",
    reportNumber = "LIGO-P2200083-v2",
    doi = "10.1103/PhysRevD.107.044020",
    journal = "Phys. Rev. D",
    volume = "107",
    number = "4",
    pages = "044020",
    year = "2023"
}

@article{Damour:2008gu,
    author = "Damour, Thibault and Iyer, Bala R. and Nagar, Alessandro",
    title = "{Improved resummation of post-Newtonian multipolar waveforms from circularized compact binaries}",
    eprint = "0811.2069",
    archivePrefix = "arXiv",
    primaryClass = "gr-qc",
    doi = "10.1103/PhysRevD.79.064004",
    journal = "Phys. Rev. D",
    volume = "79",
    pages = "064004",
    year = "2009"
}

@article{Cipriani:2026xmx,
    author = "Cipriani, Andrea and Nagar, Alessandro and Fucito, Francesco and Morales, Jos{\'e} Francisco",
    title = "{From the confluent Heun equation to a new factorized and resummed gravitational waveform for circularized, nonspinning, compact binaries}",
    eprint = "2602.08833",
    archivePrefix = "arXiv",
    primaryClass = "gr-qc",
    doi = "10.1103/s4tk-z574",
    journal = "Phys. Rev. D",
    volume = "114",
    number = "2",
    pages = "024015",
    year = "2026"
}

@article{Islam:2026zob,
    author = "Islam, Tousif and Wadekar, Digvijay and Venumadhav, Tejaswi and Zaldarriaga, Matias and Mehta, Ajit Kumar and Roulet, Javier and Zackay, Barak",
    title = "{Discovery of Interpretable Surrogates via Agentic AI: Application to Gravitational Waves}",
    eprint = "2605.11280",
    archivePrefix = "arXiv",
    primaryClass = "gr-qc",
    month = "5",
    year = "2026"
}

@article{Majumder2024DiscoveryBench,
  author        = {Majumder, Bodhisattwa Prasad and Surana, Harshit and Agarwal, Dhruv and Dalvi Mishra, Bhavana and Meena, Abhijeetsingh and others},
  title         = {{DiscoveryBench}: Towards Data-Driven Discovery with Large Language Models},
  journal       = {arXiv e-prints},
  eprint        = {2407.01725},
  archivePrefix = {arXiv},
  primaryClass  = {cs.CL},
  year          = {2024}
}

@article{Laurent2024LABBench,
  author        = {Laurent, Jon M. and Janizek, Joseph D. and Ruzo, Michael and Hinks, Michaela M. and Hammerling, Michael J. and others},
  title         = {{LAB-Bench}: Measuring Capabilities of Language Models for Biology Research},
  journal       = {arXiv e-prints},
  eprint        = {2407.10362},
  archivePrefix = {arXiv},
  primaryClass  = {cs.AI},
  year          = {2024}
}

@article{Tian2024SciCode,
  author        = {Tian, Minyang and Gao, Luyu and Zhang, Shizhuo Dylan and Chen, Xinan and Fan, Cunwei and others},
  title         = {{SciCode}: A Research Coding Benchmark Curated by Scientists},
  journal       = {arXiv e-prints},
  eprint        = {2407.13168},
  archivePrefix = {arXiv},
  primaryClass  = {cs.AI},
  year          = {2024}
}

@article{Wijk2024REBench,
  author        = {Wijk, Hjalmar and Lin, Tao and Becker, Joel and Jawhar, Sami and Parikh, Neev and others},
  title         = {{RE-Bench}: Evaluating frontier {AI} {R\&D} capabilities of language model agents against human experts},
  journal       = {arXiv e-prints},
  eprint        = {2411.15114},
  archivePrefix = {arXiv},
  primaryClass  = {cs.LG},
  year          = {2024}
}

@article{Chung2025TPBench,
  author        = {Chung, Daniel J. H. and Gao, Zhiqi and Kvasiuk, Yurii and Li, Tianyi and M{\"u}nchmeyer, Moritz and others},
  title         = {Theoretical Physics Benchmark ({TPBench}): a Dataset and Study of {AI} Reasoning Capabilities in Theoretical Physics},
  journal       = {arXiv e-prints},
  eprint        = {2502.15815},
  archivePrefix = {arXiv},
  primaryClass  = {cs.LG},
  year          = {2025}
}

@article{Zhu2025CritPt,
  author        = {Zhu, Minhui and Tian, Minyang and Yang, Xiaocheng and Zhou, Tianci and Yuan, Lifan and others},
  title         = {Probing the Critical Point ({CritPt}) of {AI} Reasoning: a Frontier Physics Research Benchmark},
  journal       = {arXiv e-prints},
  eprint        = {2509.26574},
  archivePrefix = {arXiv},
  primaryClass  = {cs.AI},
  year          = {2025}
}

@article{Kapoor2024AgentsThatMatter,
  author        = {Kapoor, Sayash and Stroebl, Benedikt and Siegel, Zachary S. and Nadgir, Nitya and Narayanan, Arvind},
  title         = {{AI} Agents That Matter},
  journal       = {arXiv e-prints},
  eprint        = {2407.01502},
  archivePrefix = {arXiv},
  primaryClass  = {cs.LG},
  year          = {2024}
}

@article{Wang2024AWM,
  author        = {Wang, Zora Zhiruo and Mao, Jiayuan and Fried, Daniel and Neubig, Graham},
  title         = {Agent Workflow Memory},
  journal       = {arXiv e-prints},
  eprint        = {2409.07429},
  archivePrefix = {arXiv},
  primaryClass  = {cs.CL},
  year          = {2024}
}

@article{Zhao2023ExpeL,
  author        = {Zhao, Andrew and Huang, Daniel and Xu, Quentin and Lin, Matthieu and Liu, Yong-Jin and Huang, Gao},
  title         = {{ExpeL}: {LLM} Agents Are Experiential Learners},
  journal       = {arXiv e-prints},
  eprint        = {2308.10144},
  archivePrefix = {arXiv},
  primaryClass  = {cs.LG},
  year          = {2023},
  note          = {AAAI 2024}
}

@article{Shi2025ToolRet,
  author        = {Shi, Zhengliang and Wang, Yuhan and Yan, Lingyong and Ren, Pengjie and Wang, Shuaiqiang and others},
  title         = {Retrieval Models Aren't Tool-Savvy: Benchmarking Tool Retrieval for Large Language Models},
  journal       = {arXiv e-prints},
  eprint        = {2503.01763},
  archivePrefix = {arXiv},
  primaryClass  = {cs.CL},
  year          = {2025},
  note          = {ACL 2025}
}

@article{Gan2025RAGMCP,
  author        = {Gan, Tiantian and Sun, Qiyao},
  title         = {{RAG-MCP}: Mitigating Prompt Bloat in {LLM} Tool Selection via Retrieval-Augmented Generation},
  journal       = {arXiv e-prints},
  eprint        = {2505.03275},
  archivePrefix = {arXiv},
  primaryClass  = {cs.AI},
  year          = {2025}
}

@article{Cuoco:2020ogp,
  author        = {Cuoco, Elena and Powell, Jade and Cavagli{\`a}, Marco and Ackley, Kendall and Bejger, Michal and others},
  title         = {Enhancing Gravitational-Wave Science with Machine Learning},
  journal       = {Mach. Learn. Sci. Tech.},
  volume        = {2},
  number        = {1},
  pages         = {011002},
  year          = {2021},
  doi           = {10.1088/2632-2153/abb93a},
  eprint        = {2005.03745},
  archivePrefix = {arXiv},
  primaryClass  = {astro-ph.HE}
}

@article{Rink:2024BHPTNRSur,
  author        = {Rink, Katie and Bachhar, Ritesh and Islam, Tousif and
                   Rifat, Nur E. M. and Gonzalez-Quesada, Kevin and
                   Field, Scott E. and Khanna, Gaurav and Hughes, Scott A.
                   and Varma, Vijay},
  title         = {Gravitational wave surrogate model for spinning,
                   intermediate mass ratio binaries based on perturbation
                   theory and numerical relativity},
  journal       = {Phys. Rev. D},
  volume        = {110},
  pages         = {124069},
  year          = {2024},
  doi           = {10.1103/PhysRevD.110.124069},
  eprint        = {2407.18319},
  archivePrefix = {arXiv},
  primaryClass  = {gr-qc}
}

@article{Dang2026SKILLER,
  author        = {Dang, Chenhao and Xiong, Siyuan and He, Conghui and Li, Weijia},
  title         = {{SKILLER}: Language-Level Reinforcement Learning for Reusable Skill Extraction in Small Language Models},
  journal       = {arXiv preprint arXiv:2608.10538},
  year          = {2026},
  eprint        = {2608.10538},
  archivePrefix = {arXiv}
}

@article{DaRe:2025glj,
    author = "Da Re, Guido and others",
    title = "{Modeling the BMS transformation induced by a binary black hole merger}",
    eprint = "2503.09569",
    archivePrefix = "arXiv",
    primaryClass = "gr-qc",
    doi = "10.1103/PhysRevD.111.124019",
    journal = "Phys. Rev. D",
    volume = "111",
    number = "12",
    pages = "124019",
    year = "2025"
}

\appendix

\begin{figure*}
  \centering
  \includegraphics[width=\textwidth]{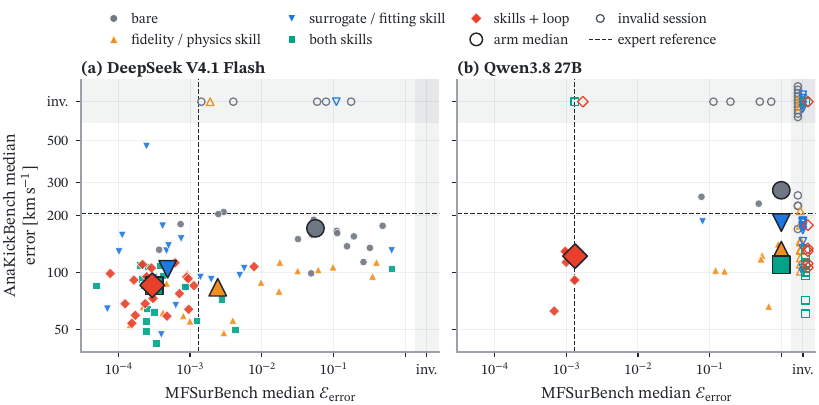}
  \caption{%
    \textbf{Effect of curated skills on two open-weight models over 20 seeds.}
    We show (a) DeepSeek V4.1 Flash and (b) Qwen3.8 27B on \mfsur and \anakick for seeds 1--20.
    Each small marker places two independent sessions at the same point by matching their seed numbers across benchmarks.
    Large outlined markers show the median for each condition on each benchmark.
    Open markers in the shaded bands indicate invalid sessions, which enter the medians at the protocol values of $\mathcal{E}=1$ on \mfsur and $272\,\mathrm{km\,s^{-1}}$ on \anakick.
    Dashed lines mark the expert references of $\mathcal{E}=1.31\times10^{-3}$ and $205\,\mathrm{km\,s^{-1}}$, respectively.
    We omit the DeepSeek both-skills point for seed 14 because the \mfsur scorer failed on that submission, leaving 19 points in that condition.%
  }
  \label{fig:open_weight_models}
\end{figure*}

\section{Open-weight models over 20 seeds}
\label{sec:open_weight_models}

The main-text comparison in Fig.~\ref{fig:arms_scores_checks_four_benches} includes DeepSeek V4.1 Flash and Qwen3.8 27B with five seeds per condition.
Here we extend the runs for the same two models on \mfsur and \anakick to 20 seeds (Fig.~\ref{fig:open_weight_models}).
Both models run through OpenRouter in our minimal tool-use harness, with the same workspace, sandbox, prompt, 60-minute limit, \$10 cap, and command rules as the Claude runs.
We compare conditions within each model and report medians that include the protocol scores assigned to invalid submissions.

Prior work finds that task-specific skills can help smaller agents approach the performance of larger models~\citep{Li2026SkillsBench,Dang2026SKILLER}.
In particular, \citet{Dang2026SKILLER} report that small open-weight Qwen models with tailored skills match strong proprietary models on single-skill tasks in SkillsBench.
With 20 seeds per condition, we can better characterize run-to-run variability and assess how curated skills and the validation loop affect held-out error and submission validity.

For DeepSeek, both curated skills lower the \mfsur median error from $5.6\times10^{-2}$ to $3.2\times10^{-4}$ and the \anakick median error from 171 to $85\,\mathrm{km\,s^{-1}}$.
On \mfsur, 16 of 19 scored runs beat the expert reference with both skills, and 19 of 20 beat it with the validation loop.
The loop reduces the median error to $3.0\times10^{-4}$, about a quarter of the expert reference and a factor of 190 below the bare median.
DeepSeek returns valid submissions in all 20 loop sessions on each benchmark.

For Qwen, the gains depend on the task.
On \anakick, both skills increase the number of valid submissions from 6 to 18 of 20 and lower the median error from the invalid-session score of 272 to $110\,\mathrm{km\,s^{-1}}$.
On \mfsur, Qwen returns valid submissions in 6 of 20 bare sessions and 1 of 20 sessions with both skills.
Adding the validation loop raises that count to 14 of 20 and brings the median error to $1.3\times10^{-3}$, close to the expert reference.
The loop's evaluation and export tools give the agent a way to check that its surrogate can be called before it submits it.

\section{Gemini results on \mfsur}
\label{sec:gemini_mfsur}

\begin{figure*}[t]
  \centering
  \includegraphics[width=\textwidth]{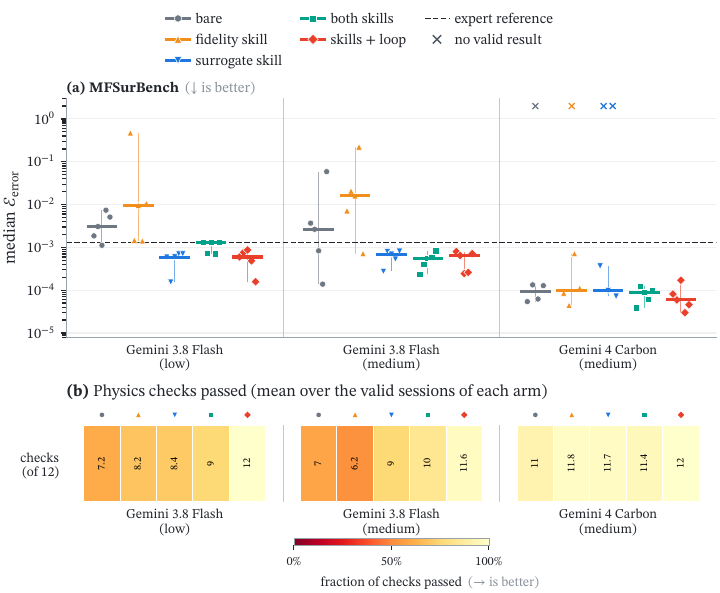}
  \caption{%
    \textbf{Held-out waveform errors and physics checks for Gemini on \mfsur.}
    We show five sessions per configuration and condition for Gemini 3.8 Flash at low and medium reasoning effort and Gemini 4 Carbon at medium effort.
    \textbf{(a)} Markers show individual session scores, horizontal bars show medians over valid sessions, and crosses mark sessions without a valid result.
    The dashed line marks the expert reference at $\mathcal{E}_{\rm error}=1.31\times10^{-3}$.
    \textbf{(b)} We report the mean number of physics checks passed out of 12 over valid sessions, with shading indicating the mean fraction passed.
    More details are in Appendix~\ref{sec:gemini_mfsur}.
    With both skills and the validation loop, Gemini 4 Carbon returns valid waveforms in all five sessions, and each passes all 12 physics checks.%
  }
  \label{fig:gemini_mfsur_arms_and_checks}
\end{figure*}

We repeat the \mfsur experiment with Gemini 3.8 Flash at low and medium reasoning effort and Gemini 4 Carbon at medium effort (Fig.~\ref{fig:gemini_mfsur_arms_and_checks}).
We use five sessions per configuration and condition and compare held-out waveform errors and physics checks across the same five conditions used for \mfsur in Fig.~\ref{fig:arms_scores_checks_four_benches}.

For Gemini 3.8 Flash, the surrogate skill alone brings the median error below the expert reference at both effort settings, while the fidelity skill alone increases the median error relative to the bare condition.
Adding the validation loop yields the highest mean physics-check count at both settings, increasing it from 7.2 to 12 out of 12 at low effort and from 7.0 to 11.6 at medium effort.
At medium effort, both skills without the loop give a slightly lower median error than the loop, even though the loop passes more checks.

Gemini 4 Carbon already reaches a median error of about $10^{-4}$ among valid bare sessions, well below the expert reference, with one invalid session out of five.
With both skills and the validation loop, all five sessions return valid results, the median error falls to about $6\times10^{-5}$, and every submission passes all 12 physics checks.

\end{document}